\documentclass[
reprint,
dcolumn,
bm,
nofootinbib,
notitlepage,
superscriptaddress]{revtex4-2}
\usepackage{lmodern}
\usepackage[latin1]{inputenc}
\usepackage[T1]{fontenc}
\usepackage{graphicx}
\usepackage{xcolor}
\usepackage{amsmath}
\usepackage{amssymb}
\usepackage{braket}
\usepackage{mathrsfs}
\usepackage{mathtools}
\usepackage{hyperref}
\usepackage{ulem}
\usepackage{upgreek}
\usepackage{pstricks-add}
\usepackage{natbib} 
\usepackage{listings}
\usepackage{tikz}
\usepackage{tcolorbox}
\usetikzlibrary{mindmap}
\usepackage{cancel}
\usepackage{algorithm2e}
\usepackage{simpler-wick}
\usepackage{pifont}
\definecolor{lightblue}{rgb}{0.145,0.6666,1}

\begin{document}
\title{Origin-invariance in cavity Born-Oppenheimer coupled cluster theory with connections to perturbation theories and random phase approximations}

\author{Eric W. Fischer}
\email{ericwfischer.sci@posteo.de}
\affiliation{Humboldt-Universit\"at zu Berlin, Institut f\"ur Chemie, Brook-Taylor-Stra\ss e 2, D-12489 Berlin, Germany}

\author{Johannes T\"olle}
\affiliation{Department of Chemistry, University of Hamburg, 22761 Hamburg, Germany; The Hamburg Centre for Ultrafast Imaging (CUI), Hamburg 22761, Germany}

\date{\today}

\let\newpage\relax

\begin{abstract}
We analyse origin-invariance in cavity Born-Oppenheimer coupled cluster (CBO-CC) theory and illustrate how CBO extensions of truncated methods like M\o ller-Plesset (MP) perturbation theory and different flavours of the random phase approximation (RPA) break this property. To this end, we concentrate on the spin-restricted CBO-CC approach with doubles excitations (CBO-RCCD) and identify all origin-dependent contributions in doubles amplitude equations. We then show that origin-dependent terms cancel exactly for the full CBO-RCCD approach rendering the model origin-invariant. A connection between CBO-RMP2/-RMP3 and origin-invariant linearized CBO-RCCD (CBO-LinRCCD) indicates that origin-dependence in CBO-RMPn models can be interpreted as truncation artefact, which becomes weaker at higher orders of perturbation theory and vanishes entirely in the infinite-order CBO-LinRCCD limit. In a second step, we identify the ring CBO-RCCD channel related to a particle-hole CBO-RPA besides a crossed-ring CBO-RCCD approximation to conserve origin-invariance. In contrast, both \textit{direct} ring and ladder approximations of CBO-RCCD connected to direct particle-hole and particle-particle CBO-RPA approaches break origin-invariance equivalently. A potential relevance of our analysis for a recently proposed extension of direct particle-hole RPA to a direct ring formulation of quantum electrodynamics CC doubles theory (QED-drCCD/QED-dRPA) is discussed. We numerically illustrate our formal analysis for selected molecular dimer systems.
\end{abstract}

\let\newpage\relax
\maketitle
\newpage

\section{Introduction}
\label{sec.intro}
The \textit{ab initio} description of strongly interacting light-matter hybrid systems realized by molecules and electromagnetic radiation spatially confined in Fabry-P\'erot cavities lies at the heart of the emerging field of polaritonic chemistry.\cite{ebbesen2016,garciavidal2021} Conceptually, \textit{ab initio} polaritonic chemistry resides at the intersection of molecular quantum mechanics and non-relativistic quantum electrodynamics (QED) and is commonly formulated via the Pauli-Fierz Hamiltonian in length-gauge representation and long-wavelength approximation.\cite{craig1984,ruggenthaler2023} With the experimental realization of two distinct light-matter interaction regimes, namely electronic strong coupling (ESC)\cite{schwartz2011,hutchison2012} and its vibrational (VSC) equivalent\cite{shalabney2015,long2015,thomas2016}, two complementary theoretical perspectives have been established. The ESC regime is approached by QED methods subject to a polaritonic partitioning of high energy  electrons and cavity modes commonly attributed to the UV/Vis sector of the electromagnetic spectrum.\cite{ruggenthaler2018,rokaj2018} In contrast, for the VSC regime as usually implemented via infrared cavities both nuclei and low-energy cavity modes are adiabatically separated from electrons within the cavity Born-Oppenheimer (CBO) framework.\cite{flick2017,flick2017cbo,fischer2023} 

The conceptual starting point is in both cases the molecular Pauli-Fierz Hamiltonian in length-gauge representation, which is inherently origin-invariant due to the combined presence of light-matter interaction and dipole self-energy (DSE) terms.\cite{ruggenthaler2023,rokaj2018} However, it was quickly realized that origin-invariance can be (partially) broken in approximate \textit{ab initio} theories addressing the adiabatic ground state problem. For example, a mean-field description of the polaritonic ground state via the QED-Hartree-Fock (QED-HF) approach leads to an origin-invariant total energy but contains an origin-dependent QED-Fock matrix.\cite{haugland2020} In consequence, molecular orbitals (MOs) carry an explicit origin-dependence, which renders a chemical interpretation difficult and additionally leads to ill-defined perturbative schemes derived from the QED-Fock operator like QED-M\o ller-Plesset (MP) and QED-CC perturbation theories.\cite{haugland2020,bauer2023} Riso, Koch and coworkers were able to resolve this issue by the development of strong-coupling QED-HF (SC-QED-HF)\cite{riso2022} and a related SC-QED-MP2 extension\cite{elmoutaoukal2025}, which exploits an explicit mixing of MOs and photonic excitations.

The adiabatic ground state problem in the CBO framework is at first glance conceptually simpler since its purely electronic as in the familiar molecular scenario.\cite{flick2017,flick2017cbo} The canonical electronic Hamiltonian is here straightforwardly extended by augmenting one- and two-electron integrals with interaction and dipole self-energy contributions.\cite{schnappinger2023,angelico2023} A distinct new property of the CBO approach is a cavity coordinate dependence of electronic energies, which introduces an additional degree of freedom determining stationary points on potential energy surfaces relevant for chemistry. It turns out that a mean-field description via the CBO-HF approach and a related CBO-MP2 extension equivalently suffer from broken origin-invariance of MOs in analogy to their QED equivalents. On a mean-field level, this similarity is understood by the cavity reaction potential (CRP) formulation of CBO-HF, which uniquely determines cavity coordinates by enforcing the non-radiative ground state condition and shares an identical Fock matrix with the QED-HF approach.\cite{fischer2024,fischer2025} Both CBO-HF and CBO-CC theories have been observed to lead to origin-invariant electronic ground state energies.\cite{schnappinger2023,angelico2023,fischer2024,fischer2025}

In this work, we shall investigate the origin-invariance aspect in \textit{ab initio} approaches to the CBO electronic ground state problem from the perspective of CC theory and its close connection to MP perturbation theories and the random phase approximation (RPA).\cite{shavitt2009,scuseria2008,scuseria2013} Specifically, we exploit the formal equivalence of CC theory accounting for electronic doubles excitations (CCD) with MPn\cite{shavitt2009}, particle-hole and particle-particle RPAs\cite{scuseria2008,scuseria2013} via truncated variants of CCD amplitude equations extended to the CBO framework. While the CBO-MP2 approach is known to break origin-invariance due to origin-dependence of underlying MOs it is currently unclear how origin-invariance is restored in full CBO-CCD amplitude equations. Moreover, a detailed understanding of the origin-invariance aspect in higher-order CBO-MP besides CBO-RPA approaches is missing so far. 

We approach those questions based on the CC channel perspective popularized by Scuseria and coworkers.\cite{shepherd2014} Specifically, we identify all individual origin-dependent terms in spin-restricted CBO-CCD (CBO-RCCD) amplitude equations and find their sum to be origin-invariant confirming recent numerical observations\cite{schnappinger2023,angelico2023,fischer2024,fischer2025}. Especially pairs of exchange-ring and crossed-ring terms are particularly relevant for restoring origin-invariance of CBO-RCCD amplitude equations. Moreover, both CBO-RMP2 and CBO-RMP3 break origin-invariance and the effect is found to be weaker at a higher perturbative order. The latter observation is discussed in context of an origin-invariant linearized CBO-RCCD (CBO-LinRCCD) neglecting quadratic amplitude contributions as infinite-order limit of CBO-RMP3. In a subsequent step, we show that only CBO variants of ring CBO-RCCD connected to a particle-hole CBO-RPA and a crossed-ring CBO-RCCD approximation are origin invariant. In contrast, both \textit{direct} particle-hole RPA and particle-particle RPA related to \textit{direct} ring and ladder CBO-RCCD channels beak this property. The results of this analysis are then discussed with respect to the electronic sector of a recently proposed extension of direct particle-hole RPA to QED-CC theory.\cite{deprince2026} We illustrate our analytic discussion via a numerical study of previously studied molecular model dimers under VSC\cite{fischer2024}, which are characterized by different dominant intermolecular interactions.

\section{Theory}
\label{sec.theory}
We briefly introduce the CBO-CCD method in CRP formulation followed by a discussion of origin-dependencies exhibited by the CBO-Fock matrix in CRP representation.

\subsection{CBO-CCD in CRP Formulation}
The spin-restricted CBO-CCD energy minimized in cavity coordinate space can be written as\cite{fischer2024,fischer2025}
\begin{align}
\mathcal{V}^{(ec)}_\mathrm{cc}
=
\mathcal{V}^{(ec)}_0
+
\mathcal{V}^{(ec)}_\mathrm{corr}
\quad,
\label{eq.cc_energy}
\end{align}
where the first term is the mean-field CBO-RHF contribution
\begin{align}
\mathcal{V}^{(ec)}_0
=
E^{(ec)}_0
+
g^2_0
\left(
\sum_i
O^{ii}_\lambda
-
\sum_{ij}
d^{ij}_\lambda
d^{ji}_\lambda
\right)
+
V_{nn}
\quad,
\label{eq.mean_field_crp}
\end{align}
composed of the canonical RHF energy expression, $E^{(ec)}_0$, a mean-field electronic dipole-fluctuation correction depending on the light-matter coupling constant, $g_0$, besides the canonical nuclear Coulomb interaction potential, $V_{nn}$, respectively. The dipole fluctuation term contains an electronic quadrupole matrix element, $O^{ii}_\lambda$, for cavity-mode polarization, $\lambda$, and an exchange-type correction determined by respectively polarization-projected electronic dipole matrix elements, $d^{ij}_\lambda$. We follow here the usual conventions for MO subspaces with $i,j,k,l$ and $a,b,c,d$ resembling occupied and virtual MOs, while general MOs are labelled by $p,q,r,s$, respectively.  

The second term in Eq.\eqref{eq.cc_energy} is the spin-restricted CBO-CCD correlation energy
\begin{align}
\mathcal{V}^{(ec)}_\mathrm{corr}
&=
\sum_{aibj}
\left(
2
\tilde{g}_{aibj}
-
\tilde{g}_{ajbi}
\right)
t^{ab}_{ij}
\quad,
\label{eq.ecorr_crpccd}
\end{align}
with CBO electron repulsion integrals (CBO-ERIs) given in Mulliken notation, $\tilde{g}_{aibj}=(ai\vert bj)+g^2_0 d^{ai}_\lambda d^{bj}_\lambda$, and electronic doubles amplitudes, $t^{ab}_{ij}$, respectively. We exploit here the CRP formulation of both CBO-RHF and CC theories, which provides a cavity coordinate free reformulation of the CBO electronic ground state problem.\cite{fischer2024,fischer2025} We note for completeness that the CBO-RCCD energy in Eq.\eqref{eq.cc_energy} results from a linearised approximation of the nonlinear CRP-CCD Lagrangian equivalent to the canonical CCD, which optimizes the cavity coordinate in the correlated scenario on a mean-field level of theory. A detailed discussion and derivation of CBO-HF and CBO-CC in CRP formulation is provided in Ref.\cite{fischer2025}. 

\subsection{CBO-Fock Matrix and Origin-Dependence}
We shall now illustrate how origin-dependencies emerge in CBO-RHF theory due to the presence of the electronic DSE component. The CBO-Fock matrix in CRP representation is given by\cite{fischer2025}
\begin{align}
\tilde{f}^{pq}_\lambda
&=
f_{pq}
+
\dfrac{g^2_0}{2}
O^{pq}_\lambda
-
g^2_0
\sum_k
d^{pk}_\lambda
d^{kq}_\lambda
\quad,
\label{eq.crp_fockian}
\end{align}
where the first term reflects the canonical (spin-restricted) Fock matrix while the second and third term account for dipole-fluctuation corrections (\textit{cf.} Eq.\eqref{eq.mean_field_crp}). As initially discussed by Haugland \textit{et al.} in the context of QED-HF theory\cite{haugland2020}, dipole and quadrupole matrix elements transform under an origin-shift, $\Delta_\lambda=-e\Delta r_\lambda$, along the cavity-mode polarization axis, $\lambda$, as
\begin{align}
d^{pq}_\lambda
&\to
d^{pq}_\lambda
+
\Delta_\lambda
\delta_{pq}
\quad,
\label{eq.dipole_origin}
\vspace{0.2cm}
\\
O^{pq}_\lambda
&\to
O^{pq}_\lambda
+
2
\Delta_\lambda
d^{pq}_\lambda
+
\Delta^2_\lambda
\delta_{pq}
\quad.
\label{eq.quadrupole_origin}
\end{align}
This shift is purely electronic and therefore relevant for both neutral and ionic molecular systems. It was furthermore shown that the mean-field dipole fluctuation correction in Eq.\eqref{eq.mean_field_crp} is origin-invariant.\cite{fischer2025} In contrast, CBO-Fock matrix elements in Eq.\eqref{eq.crp_fockian} are in general not origin-invariant (\textit{cf.} Appendix \ref{subsec.details_cbo_fock}) but transform as
\begin{align}
\tilde{f}^{ij}_\lambda 
&\to
\tilde{f}^{ij}_\lambda 
- 
g^2_0
\left(
\Delta_\lambda 
d^{ij}_\lambda 
+ 
\tfrac{1}{2}
\Delta^2_\lambda
\delta_{ij}
\right)
\quad,
\label{eq.fock_oo_origin}
\vspace{0.2cm}
\\
\tilde{f}^{ab}_\lambda 
&\to
\tilde{f}^{ab}_\lambda 
+
g^2_0
\left(
\Delta_\lambda 
d^{ab}_\lambda 
+ 
\tfrac{1}{2}
\Delta^2_\lambda
\delta_{ab}
\right)
\quad,
\label{eq.fock_vv_origin}
\vspace{0.2cm}
\\
\tilde{f}^{ai}_\lambda 
&\to
\tilde{f}^{ai}_\lambda 
\quad,
\label{eq.fock_ov_origin}
\end{align}
where occupied an virtual blocks behave antisymmetrically. The off-diagonal block of the Fock matrix is strictly origin-independent and so is Brillouin's theorem
\begin{align}
\tilde{f}^{ai}_\lambda 
&=
0
\quad.
\label{eq.brillouin}
\end{align}
We emphasize that this result is equivalent to the findings of Koch and coworkers for the QED-Fock matrix\cite{haugland2020}, which is identical to Eq.\eqref{eq.crp_fockian}.\cite{fischer2025}

\section{CBO-RCCD and Origin-Invariance}
\label{sec.cbo_rccd_channels}
We shall now turn to a detailed analysis CBO-RCCD amplitude equations from the perspective of origin-invariance. In this context, we will leverage a spin-restricted equivalent of the channel decomposition by Scuseria and coworkers\cite{shepherd2014}, which allows us exploit a related connection to particle-hole and particle-particle RPA approaches\cite{scuseria2008,scuseria2013} extended to the CBO framework. CBO-RCCD amplitude equations are here formally equivalent to their canonical RCCD counterparts with the only difference being CBO-ERIs generally written as\cite{fischer2025}
\begin{align}
\tilde{g}_{pqrs}
&=
(pq\vert rs)
+
g^2_0
d^{pq}_\lambda
d^{rs}_\lambda
\quad.
\label{eq.cbo_eri}
\end{align}
We take here the opportunity to provide a detailed presentation of well-established RCCD ampltiude equations to keep our work self-contained. We furthermore note that our work is restricted to the CBO electronic ground state problem and potential extensions to excited states or properties should be handled carefully.

\subsection{Amplitude Equations}
We consider RCCD amplitude equations in the form\cite{nooijen1992}
\begin{widetext}
\begin{multline}
\tilde{\Delta}^{ab}_{ij}
t^{ab}_{ij}
=
P(ij\vert ab)
\bigg(
\dfrac{1}{2}
\tilde{g}_{aibj}
+
\sum_c
U^{(2)}_{ac}
t^{cb}_{ij}
-
\sum_k
U^{(2)}_{ki}
t^{ab}_{kj}
+
\dfrac{1}{2}
\sum_{cd}
W^{(1)}_{acbd}
t^{cd}_{ij}
+
\dfrac{1}{2}
\sum_{kl}
W^{(1)}_{kilj}
t^{ab}_{kl}
\\
-
\sum_{kc}
(
W^{(1)}_{kcbj}
+
\dfrac{1}{2}
W^{(2)}_{kcbj}
)
t^{ac}_{ki}
+
\sum_{kc}
(
\tilde{g}_{kcbj}
+
W^{(1)}_{kcbj}
)
t^{ac}_{ik}
-
\sum_{kc}
\tilde{g}_{kiac}
t^{cb}_{kj}
-
\dfrac{1}{2}
\sum_{kc}
(
\tilde{g}_{kibc}
+
W^{(1)}_{kibc}
)
t^{ac}_{kj}
\bigg)
\quad,
\label{eq.rccd_amplitudes}
\end{multline}
\end{widetext}
with orbital energy difference
\begin{align}
\tilde{\Delta}^{ab}_{ij}
&=
\tilde{\varepsilon}_i
+
\tilde{\varepsilon}_j
-
\tilde{\varepsilon}_a
-
\tilde{\varepsilon}_b
\quad,
\end{align}
and $P(ij\vert ab)=1+\hat{P}_{ij}\hat{P}_{ab}$. We like to emphasize that the only difference between Eq.\eqref{eq.rccd_amplitudes} and canonical RCCD amplitude equations is the appearance of CBO-ERIs given in Eq.\eqref{eq.cbo_eri}. Intermediate contractions in Eq.\eqref{eq.rccd_amplitudes} are given by\cite{nooijen1992}
\begin{align}
U^{(2)}_{ac}
&=
(
\tilde{f}^{ac}_\lambda
-
\tilde{\varepsilon}_a
\delta_{ac}
)
-
\sum_{kld}
\tilde{L}_{kcld}
t^{ad}_{kl}
\quad,
\label{eq.U2vv}
\vspace{0.2cm}
\\
U^{(2)}_{ki}
&=
(
\tilde{f}^{ki}_\lambda
-
\tilde{\varepsilon}_i
\delta_{ki}
)
+
\sum_{lcd}
\tilde{L}_{kcld}
t^{cd}_{il}
\quad,
\label{eq.U2oo}
\end{align}
with
\begin{align}
\tilde{L}_{kcld}
&=
2
\tilde{g}_{kcld}
-
\tilde{g}_{kdlc}
\quad.
\label{eq.L_cbo_eris}
\end{align}
Corresponding four-index quantities read
\begin{align}
W^{(1)}_{acbd}
&=
\tilde{g}_{acbd}
\quad,
\label{eq.W1vvvv}
\vspace{0.2cm}
\\
W^{(1)}_{kilj}
&=
\tilde{g}_{kilj}
+
\sum_{cd}
\tilde{g}_{kcld}
t^{cd}_{ij}
\quad,
\label{eq.W1oooo}
\end{align}
for occupied and virtual subspaces, while mixed equivalents are given by
\begin{align}
W^{(1)}_{kcbj}
&=
\tilde{g}_{kcbj}
+
\displaystyle\sum_{ld}
\tilde{L}_{kcld}
t^{db}_{lj}
\quad,
\label{eq.W1ovvo}
\vspace{0.2cm}
\\
W^{(2)}_{kcbj}
&=
-
\displaystyle\sum_{ld}
\tilde{g}_{kcld}
t^{bd}_{lj}
\quad,
\label{eq.W2ovvo}
\vspace{0.2cm}
\\
W^{(1)}_{kibc}
&=
\tilde{g}_{kibc}
-
\sum_{ld}
\tilde{g}_{kdlc}
t^{db}_{il}
\quad.
\label{eq.W1oovv}
\end{align}

\subsection{Channel Decomposition}
Following the classification leveraged by Scuseria and coworkers\cite{scuseria2008,scuseria2013,shepherd2014}, we decompose the CBO-RCCD amplitude equations \eqref{eq.rccd_amplitudes} into different channels compactly written as
\begin{align}
\tilde{\Delta}^{ab}_{ij}
t^{ab}_{ij}
&=
\tilde{g}_{aibj}
+
\mathrm{M}^{ab}_{ij}
+
\mathrm{F}^{ab}_{ij}
+
\mathrm{L}^{ab}_{ij}
+
\mathrm{R}^{ab}_{ij}
+
\mathrm{cR}^{ab}_{ij}
\,,
\label{eq.rccd_amplitudes_channels}
\end{align}
with the left-hand side being equivalent to Eq.\eqref{eq.rccd_amplitudes}. The first term on the right-hand side is known as driver and the second one reflects the mosaic channel
\begin{multline}
\mathrm{M}^{ab}_{ij}
=
-
P(ij\vert ab)
\sum_{kcld}
\tilde{L}_{kcld}
t^{ad}_{kl}
t^{cb}_{ij}
\\
-
P(ij\vert ab)
\sum_{kcld}
\tilde{L}_{kcld}
t^{cd}_{il}
t^{ab}_{kj}
\quad,
\label{eq.rccd_mosaic}
\end{multline}
which can be interpreted as effective one-particle/hole renormalization.\cite{scuseria2013} With the definition in Eq.\eqref{eq.L_cbo_eris}, we find that CBO-ERIs contain here exclusively occupied-virtual index pairs in line with the driver term such that the DSE contribution is origin-invariant due to orthogonality of MOs (\textit{cf.} Eq.\eqref{eq.dipole_origin}). The remaining four contributions in Eq.\eqref{eq.rccd_amplitudes_channels} exhibit an origin-dependence as discussed in the next section. Here we have Fock contributions
\begin{multline}
\mathrm{F}^{ab}_{ij}
=
\sum_c
\Delta 
\tilde{f}^{ac}_\lambda 
t^{cb}_{ij}
+
\sum_c
\Delta
\tilde{f}^{cb}_\lambda 
t^{ac}_{ij}
\\
-
\sum_k
\Delta
\tilde f^{ki}_\lambda 
t^{ab}_{kj}
-
\sum_k
\Delta
\tilde f^{kj}_\lambda 
t^{ab}_{ik}
\quad,
\label{eq.rccd_fock}
\end{multline}
with
\begin{align}
\Delta 
\tilde{f}^{pq}_\lambda 
&=
\tilde{f}^{pq}_\lambda
-
\tilde{\varepsilon}_q
\delta_{pq}
\quad,
\end{align}
accounting for origin-dependence of canonical CBO-MOs and shift-induced MO mixing, which transform under an origin-shift as given in Eqs.\eqref{eq.fock_oo_origin} and \eqref{eq.fock_vv_origin}, respectively. The next term resembles the ladder channel  
\begin{align}
\mathrm{L}^{ab}_{ij}
=
\sum_{cd}
\tilde{g}_{acbd}
t^{cd}_{ij}
+
\sum_{kl}
\tilde{g}_{kilj}
t^{ab}_{kl}
+
\sum_{klcd}
\tilde{g}_{kcld}
t^{cd}_{ij}
t^{ab}_{kl}
\,,
\label{eq.rccd_ladder}
\end{align}
which describes particle-particle/hole-hole excitation processes. We may already note here that origin-dependence arises due to occupied-occupied/virtual-virtual index pairs in CBO-ERIs of the linear contributions. The ring channel 
\begin{align}
\mathrm{R}^{ab}_{ij}
&=
\mathrm{dR}^{ab}_{ij}
+
\mathrm{xR}^{ab}_{ij}
\quad,
\label{eq.rccd_ring}
\end{align}
related to particle-hole excitations decomposes into a direct and an exchange ring contribution, $\mathrm{dR}^{ab}_{ij}$ and $\mathrm{xR}^{ab}_{ij}$, with the former being given by
\begin{align}
\mathrm{dR}^{ab}_{ij}
=
2
P(ij\vert ab)
\sum_{kc}
\tilde{g}_{kcbj}
t^{ac}_{ik}
+
4
\displaystyle\sum_{kcld}
\tilde{g}_{kcld}
t^{db}_{lj}
t^{ac}_{ik}
\quad,
\label{eq.rccd_dring}
\end{align}
while the latter reads
\begin{multline}
\mathrm{xR}^{ab}_{ij}
=
-
P(ij\vert ab)
\sum_{kc}
\tilde{g}_{kiac}
t^{cb}_{kj}
\\
-
P(ij\vert ab)
\sum_{kc}
\bigg(
\tilde{g}_{kcbj}
t^{ac}_{ki}
+
2
\tilde{L}_{kcld}
t^{bd}_{jl}
t^{ac}_{ki}
\bigg)
\\
+
\dfrac{1}{2}
\sum_{kcld}
\tilde{g}_{kcld}
t^{db}_{jl}
t^{ac}_{ki}
-
\sum_{kcld}
\tilde{g}_{kdlc}
t^{bd}_{jl}
t^{ca}_{ki}
\quad.
\label{eq.rccd_xring}
\end{multline}
The last term of Eq.\eqref{eq.rccd_amplitudes_channels} resembles another distinct ring-type contribution denoted as crossed-ring channel
\begin{align}
\mathrm{cR}^{ab}_{ij}
=
-
P(ij\vert ab)
\sum_{kc}
\tilde{g}_{kibc}
t^{ac}_{kj}
+
\dfrac{1}{2}
\sum_{klcd}
\tilde{g}_{kdlc}
t^{db}_{il}
t^{ac}_{kj}
\,,
\label{eq.cring_rccd}
\end{align}
which ensure the correct fermionic antisymmetry of doubles amplitude equations.\cite{scuseria2013} 

\subsection{Origin-Invariance}
\label{sec.origin_independence_amplitudes}
We shall now analyse the origin-dependence of individual CBO-RCCD channels in detail and show that related shifts cancel exactly. The driver term, $\tilde{g}_{aibj}$, in Eq.\eqref{eq.rccd_amplitudes_channels} is origin-invariant as noted before and the CBO-Fock contribution transforms as (\textit{cf.} Appendix \ref{subsec.cbo_rccd_channels})
\begin{align}
\mathrm{F}^{ab}_{ij}
\to
\mathrm{F}^{ab}_{ij}
+
\Delta^\mathrm{vv}_{aibj}
+
\bar{\Delta}^\mathrm{vv}_{aibj}
+
\Delta^\mathrm{oo}_{aibj}
+
\bar{\Delta}^\mathrm{oo}_{aibj}
\quad,
\label{eq.rccd_fock_shift}
\end{align}
where we introduced shift-corrections for virtual (v) and occupied (o) subspaces
\begin{align}
\begin{matrix}
\Delta^\mathrm{vv}_{aibj}
=
g^2_0
(
\Delta_\lambda
d^{ac}_\lambda
t^{cb}_{ij}
+
\tfrac12
\Delta^2_\lambda
t^{ab}_{ij}
)
\vspace{0.2cm}
\\
\bar{\Delta}^\mathrm{vv}_{aibj}
=
g^2_0
(
\Delta_\lambda
d^{bc}_\lambda
t^{ac}_{ij}
+
\tfrac12
\Delta^2_\lambda
t^{ab}_{ij}
)
\end{matrix}
\quad,
\label{eq.fock_shift_vv}
\end{align}
and
\begin{align}
\begin{matrix}
\Delta^\mathrm{oo}_{aibj}
=
g^2_0
(
\Delta_\lambda
d^{ki}_\lambda
t^{ab}_{kj}
+
\tfrac12
\Delta^2_\lambda
t^{ab}_{ij}
)
\vspace{0.2cm}
\\
\bar{\Delta}^\mathrm{oo}_{aibj}
=
g^2_0
(
\Delta_\lambda
d^{kj}_\lambda
t^{ab}_{ik}
+
\tfrac12
\Delta^2_\lambda
t^{ab}_{ij}
)
\end{matrix}
\quad.
\label{eq.fock_shift_oo}
\end{align}
Both pairs are naturally connected by the transposition $P_{ij}P_{ab}$ and are explicitly dependent on electronic doubles amplitudes, which will become relevant for the discussion in Sec.\ref{sec.mpn_rpa}. We may now leverage those shift corrections to characterize origin-dependent contributions of the remaining channels, specifically, ladder, exchange-ring and crossed-ring components as (\textit{cf.} Appendix \ref{subsec.cbo_rccd_channels})
\begin{align}
\mathrm{L}^{ab}_{ij}
&\to
\mathrm{L}^{ab}_{ij}
+
\Delta^\mathrm{vv}_{aibj}
+
\bar{\Delta}^\mathrm{vv}_{aibj}
+
\Delta^\mathrm{oo}_{aibj}
+
\bar{\Delta}^\mathrm{oo}_{aibj}
\quad,
\label{eq.rccd_ladder_shift}
\vspace{0.2cm}
\\
\mathrm{xR}^{ab}_{ij}
&\to
\mathrm{xR}^{ab}_{ij}
-
\left(
\Delta^\mathrm{oo}_{aibj}
+
\Delta^\mathrm{vv}_{aibj}
+
\bar{\Delta}^\mathrm{oo}_{aibj}
+
\bar{\Delta}^\mathrm{vv}_{aibj}
\right)
\,,
\label{eq.rccd_xring_shift}
\vspace{0.2cm}
\\
\mathrm{cR}^{ab}_{ij}
&\to
\mathrm{cR}^{ab}_{ij}
-
\left(
\Delta^\mathrm{oo}_{aibj}
+
\Delta^\mathrm{vv}_{aibj}
+
\bar{\Delta}^\mathrm{oo}_{aibj}
+
\bar{\Delta}^\mathrm{vv}_{aibj}
\right)
\,.
\label{eq.rccd_cring_shift}
\end{align}
We immediately find that the sum $\mathrm{F}^{ab}_{ij}+\mathrm{L}^{ab}_{ij}+\mathrm{xR}^{ab}_{ij}+\mathrm{cR}^{ab}_{ij}$ is origin-invariant as all shift-contributions cancel exactly. Notably, the \textit{direct} component of the ring channel, $\mathrm{dR}^{ab}_{ij}$, in Eq.\eqref{eq.rccd_dring} is individually origin-invariant. Hence, full CBO-RCCD amplitude equations \eqref{eq.rccd_amplitudes_channels} are origin-invariant confirming numerical results. 

\section{Connection to CBO-MP$\mathrm{n}$ and CBO-RPA}
\label{sec.mpn_rpa}
We may now exploit the correspondence between truncated RCCD amplitude equations and M\o ller-Plesset perturbation theory (MPn) as well as different flavours of the random phase approximation (RPA) to discuss their extension to the CBO framework from the perspective of origin-invariance. 

The simplest example is the (spin-restricted) CBO-MP2 (CBO-RMP2) approach, which follows from CBO-RCCD by retaining only the driver and CBO-Fock terms in Eq.\eqref{eq.rccd_amplitudes_channels} as
\begin{align}
\tilde{\Delta}^{ab}_{ij}
t^{ab(1)}_{ij}
&=
\tilde{g}_{aibj}
+
\mathrm{F}^{ab}_{ij}
\quad,
\label{eq.cbo_rmp2}
\end{align}
where first-order amplitudes, $t^{ab(1)}_{ij}$, give with Eq.\eqref{eq.ecorr_crpccd} the CBO-RMP2 correlation energy. We recall now that the CBO-Fock contribution increases with increasing origin-displacement, $\Delta_\lambda$ (\textit{cf.} Eq.\eqref{eq.rccd_fock_shift}), such that the denominator of the CBO-RMP2 correction vanishes accordingly leading to an artificial mean-field energy in the dissociation limit. Moreover, $\mathrm{F}^{ab}_{ij}$ introduces an $\Delta_\lambda$-dependent orbital mixing in occupied and virtual subspaces absent in canonical MP2. A straightforward extension to CBO-RMP3 determined by second-order amplitudes, $t^{ab(2)}_{ij}$, is obtained by first neglecting all quadratic terms on the right-hand side of Eq.\eqref{eq.rccd_amplitudes_channels} and replacing amplitudes in linear terms by $t^{ab(1)}_{ij}$ obtained from Eq.\eqref{eq.cbo_rmp2} (\textit{cf.} Appendix \ref{subsec.rmpn} for details).\cite{shavitt2009} We will illustrate in Sec.\ref{sec.num_exp} that the origin-dependence is then significantly mitigated although results still strongly deviate from the full CBO-RCCD approach. An interesting observation in this context relates to the origin-invariance of the linearized CBO-RCCD (CBO-LinRCCD) model, which accounts only for terms linear in doubles amplitudes and is approximated by CBO-RMP3. Specifically, MP3 approximates the LinRCCD up to second-order in amplitudes whereas LinRCCD formally resembles an infinite-order summation of amplitude corrections as briefly discussed in Appendix \ref{subsec.rmpn}.

We turn now to RPA approaches in the CBO framework, specifically extensions of the well known particle-hole (ph) and particle-particle (pp) RPA whose connection to CCD theory have been established in Refs.\cite{scuseria2008} and \cite{scuseria2013}. Along those lines, direct CBO-RPA (CBO-dRPA) and particle-particle CBO-RPA (CBO-ppRPA) can be related to doubles amplitude equations
\begin{align}
\tilde{\Delta}^{ab}_{ij}
t^{ab}_{ij}
&=
\tilde{g}_{aibj}
+
\mathrm{F}^{ab}_{ij}
+
\mathrm{dR}^{ab}_{ij}
\quad,
\label{eq.cbo_drrccd}
\vspace{0.2cm}
\\
\tilde{\Delta}^{ab}_{ij}
t^{ab}_{ij}
&=
\tilde{g}_{aibj}
+
\mathrm{F}^{ab}_{ij}
+
\mathrm{L}^{ab}_{ij}
\quad.
\label{eq.cbo_lrccd}
\end{align}
The analysis in Sec.\eqref{sec.origin_independence_amplitudes} showed that both Fock and ladder contributions, $\mathrm{F}^{ab}_{ij}$ and $\mathrm{L}^{ab}_{ij}$, are origin-dependent such that both CBO-dRPA and CBO-ppRPA break origin-invariance. Notably, for Eq.\eqref{eq.cbo_drrccd} origin-dependence is completely related to the CBO-Fock contribution in analogy to CBO-RMP2 whereas Eq.\eqref{eq.cbo_lrccd} suffers additionally from origin-dependence of the ladder component. We may restore origin-invariance of the direct ring channel by accounting for the related exchange contribution formally equivalent to a CBO-RPA characterized by
\begin{align}
\tilde{\Delta}^{ab}_{ij}
t^{ab}_{ij}
&=
\tilde{g}_{aibj}
+
\mathrm{F}^{ab}_{ij}
+
\mathrm{dR}^{ab}_{ij}
+
\mathrm{xR}^{ab}_{ij}
\quad.
\label{eq.cbo_rrccd}
\end{align}
Shifts related to $\mathrm{xR}^{ab}_{ij}$ and $\mathrm{F}^{ab}_{ij}$ cancel exactly (\textit{cf.} Eqs.\eqref{eq.rccd_fock_shift} and \eqref{eq.rccd_xring_shift}). We note in passing that ring doubles amplitude equations \eqref{eq.cbo_rrccd} are formally similar to the RPA eigenvalue problem but the RPA correlation energy differs by a factor of two from the ring-CCD equivalent.\cite{scuseria2008} We eventually find that that a RPA-like crossed-ring CBO-RCCD approach (CBO-cRCCD) as defined by
\begin{align}
\tilde{\Delta}^{ab}_{ij}
t^{ab}_{ij}
&=
\tilde{g}_{aibj}
+
\mathrm{F}^{ab}_{ij}
+
\mathrm{cR}^{ab}_{ij}
\quad,
\label{eq.cbo_crccd}
\end{align}
is also origin-invariant in the CBO framework as shifts induced by $\mathrm{F}^{ab}_{ij}$ and $\mathrm{cR}^{ab}_{ij}$ compensate in analogy to exchange-ring and CBO-Fock shifts (\textit{cf.} Eqs.\eqref{eq.rccd_fock_shift}, \eqref{eq.rccd_cring_shift}). 
\begin{figure*}[hbt!]
\begin{center}
\includegraphics[scale=1.0]{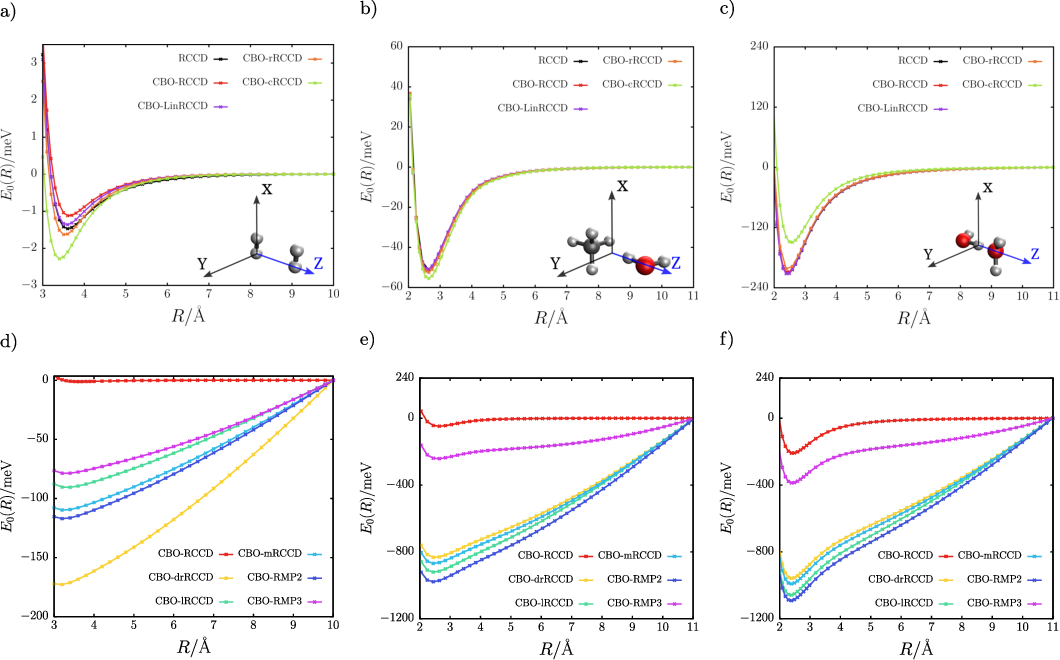}
\end{center}
\renewcommand{\baselinestretch}{1.}
\caption{\textbf{Top row:} Interaction potentials of selected molecular dimer models relative to dissociation limit for a) van-der-Waals ((H$_2$)$_2$), b) dipole-induced-dipole (CH$_4$-H$_2$O) and c) dipole-dipole ((H$_2$O)$_2$) interactions obtained with different origin-invariant CBO-RCCD methods (approximations), aug-cc-pVDZ basis set, cavity mode polarization $\lambda=z$ and light-matter interaction strength, $g_0=0.03\sqrt{E_h}/ea_0$. \textbf{Bottom row:} Interaction potentials of same systems as in top row obtained with different origin-dependent CBO-RCCD approximations.}
\label{fig.cbo_channel}
\end{figure*}

We shall close this section by discussing related origin-invariance aspects of a recently proposed drCCD/dRPA generalization to the mixed electron-photon sector of QED-CC theory\cite{deprince2026}: The authors of this study established a formal correspondence between a direct-ring approximation of the QED-CC approach accounting for electronic, photonic and mixed electron-photon doubles excitations (QED-drCCD) and a QED extension of direct RPA (QED-dRPA). We find the electronic doubles amplitude equations of the QED-drCCD approach (\textit{cf.} Eqs.(22)-(23) in Ref.\cite{deprince2026}) to contain the same DSE-modified electronic components as the CBO-drCCD approximation in Eq.\eqref{eq.cbo_drrccd} augmented by cross terms subject to electronic and mixed doubles amplitudes. The latter originate entirely from the light-matter interaction, which contributes in this context only occupied-virtual transition dipole moments and is therefore origin-invariant (\textit{cf.} Eq.\eqref{eq.dipole_origin}). We may thus conclude that electronic amplitudes break origin-invariance in QED-drCCD due to origin-dependent MOs (\textit{cf.} Sec.\ref{sec.theory}) in analogy to the herein discussed CBO-drCCD approach. Origin-invariance is restored in analogy to CBO-rCCD in Eq.\eqref{eq.cbo_rrccd} via the equivalently discussed full ring equivalent QED-rCCD\cite{deprince2026}, which additionally accounts for exchange contributions. An in depth discussion of similarities and differences between CBO- and QED-CC theories might be a desirable future project.   

\section{Numerical Results and Discussion}
\label{sec.num_exp}
We illustrate the results of our formal analysis now via numerical studies of selected molecular dimer models for van-der-Waals ((H$_2$)$_2$), dipole-induced-dipole (CH$_4$-H$_2$O) and dipole-dipole ((H$_2$O)$_2$) interactions.\cite{fischer2024} We restrict the discussion here to a single cavity-mode polarization chosen parallel to the dissociation axis with $\lambda=z$. All results have been obtained via a Python-based implementation of CBO-RCCD theory exploiting the functionality of PySCF.\cite{sun2018,sun2020,gitcboqchem} We use a aug-cc-pVDZ basis set for all calculations in line with the CBO-RCCSD/aug-cc-pVDZ results discussed by Ref.\cite{fischer2024} and chose the common origin for electronic dipole integrals to be the origin of the molecular frame at $\underline{0}=(0,0,0)$.

In Fig.\ref{fig.cbo_channel}, we show results for different origin-invariant (top row) and origin-dependent (bottom row) CBO-RCCD approximations. Molecular reference results equivalent to $g_0=0.0$ are provided in Appendix \ref{subsec.dimer_dissociation}. We recall from Ref.\cite{fischer2024} that a cavity-mode polarization parallel to the dissociation axis ($\lambda=z$) led to a destabilization of the dimers, which is most pronounced for vdW-interaction due to its relatively small energy scale. By comparison of origin-invariant ring (CBO-rRCCD) and crossed-ring (CBO-cRCCD) approximations relative to the full CBO-RCCD and the linearized CBO-RCCD (CBO-LinRCCD) results, we find only the latter two qualitatively reproducing the CBO-RCCSD result\cite{fischer2024}. The CBO-rRCCD approach indicates in contrast a stabilized equilibrium configuration with a slightly shifted equilibrium bond length for (H$_2$)$_2$ and does not qualitatively capture the reference long-range behaviour. For CH$_4$-H$_2$O and (H$_2$O)$_2$, we observe an inversion of this trend leading to a stronger destabilization of water-dimer relative to the reference. Interestingly, the CBO-cRCCD results are qualitatively identical to the molecular reference calculation shown in Appendix \ref{subsec.dimer_dissociation} and do not exhibit qualitatively relevant observable signatures of light-matter interaction.

In the bottom row of Fig.\ref{fig.cbo_channel}, we depict results obtained with origin-dependent CBO-RCCD approximations relative to the well-behaved CBO-RCCD reference. Specifically, we consider direct ring (CBO-drRCCD), ladder (CBO-lRCCD) and mosaic (CBO-mRCCD) channels besides second and third order perturbative results (CBO-RMP2/-RMP3). We recall from the analysis of Sec.\ref{sec.cbo_rccd_channels} that CBO-drRCCD, CBO-mRCCD and CBO-RMP2 suffer from broken origin-invariance due to the CBO-Fock contribution (\textit{cf.} Eq.\ref{eq.rccd_fock_shift}) while the remaining two approaches additionally contain other origin-dependent amplitude contributions like the linear ladder contributions. We may start by comparing CBO-RMP2 with its third-order counterpart, which shows that interaction potentials are qualitatively improved for all systems at higher orders of perturbation theory but still deviate significantly from the origin-invariant reference result. Turning to CBO-RCCD channels, we find the (H$_2$)$_2$ dimer to behave numerically distinct from the other two systems. The latter show a significant failure of all methods but exhibit a similar trend with the ladder approximations being energetically below mosaic and direct-ring results. This ordering is reversed for the (H$_2$)$_2$ dimer where the strongest stabilization is found for CBO-drCCD.

In summary, we only find the linearisation approximation (CBO-LinRCCD) of CBO-RCCD to preserve origin-invariance and faithfully reproducing results qualitatively. This observation is obviously restricted to the herein discussed model dimers but indicates that a straightforward extension of established electronic structure methods to the CBO framework should be handled carefully especially when involving additional approximations like the herein discussed channel truncations.  

\section{Conclusion}
\label{sec.conclusion}
We analysed spin-restricted CBO-CC theory accounting for doubles excitations (CBO-RCCD) and related channel approximations with respect to origin-invariance of the underlying doubles amplitude equations. We identified all relevant terms exhibiting origin-dependence due to the presence of dipole self-energy contributions to electron repulsion integrals and formally showed that CBO-RCCD amplitude equations are origin-invariant as indicated by recent numerical studies. We furthermore showed that a ring CBO-RCCD approach connected to a CBO extension of particle-hole RPA (CBO-RPA) is origin-invariant in contrast to its direct-ring equivalent (CBO-drRCCD/CBO-dRPA). Potential consequences in terms of broken origin-invariance in the electronic sector of a recently proposed QED-drCCD/QED-dRPA connection were illustrated. Another origin-invariant approximation to CBO-RCCD was found in terms of the crossed-ring channel while the ladder equivalent connected to a particle-particle CBO-RPA was identified to suffer from origin dependencies. A numerical analysis of recently studied molecular dimer systems illustrated our formal results. We found origin-dependence of different channel truncations to be system dependent while higher-order corrections in M\o ller-Plesset perturbation theory are capable of partially mitigating origin-dependence. The latter can be understood in the context of linearized CBO-RCCD (CBO-LinRCCD) neglecting quadratic amplitude terms, which is found to be origin-invariant and connected to an infinite-order summation of perturbative amplitude corrections. In particular, CBO-LinRCCD qualitatively captures light-matter interaction effects of the full reference calculation.

In conclusion, we observe approximative \textit{ab initio} approaches derived from truncations of the  CBO-CC doubles amplitude equations to be either not well-behaved from the perspective of origin-invariance or to not qualitatively reproduce reference results. It may thus be beneficial to keep those aspects in mind when developing \textit{ab initio} methods in the CBO framework. Moreover, our analysis shows that the development of a fully origin-invariant CBO-MO theory underlying correlated wave function methods would help to circumvent this problematic aspect. We shall close this work by noting that such an attempt can definitively benefit from a comparison to SC-QED-HF\cite{riso2022}, which solves the origin-invariance issue by allowing for ``some'' electron-photon correlation on an effective mean-field level. However, this approach has no natural counterpart in the CBO framework, which adiabatically separates electrons and cavity modes. One might therefore question the role of the effective photon ``coordinate'' in \textit{ab initio} CBO theories.

\section*{Acknowledgements}
E.W. Fischer acknowledges funding by the Deutsche Forschungsgemeinschaft (DFG, German Research Foundation) through DFG project 536826332. J. T\"olle acknowledges funding from the Fonds der Chemischen Industrie (FCI) via a Liebig fellowship and support by the Cluster of Excellence "CUI: Advanced Imaging of Matter" of the Deutsche Forschungsgemeinschaft (DFG) (EXC 2056, funding ID 390715994). This work was funded by the Deutsche Forschungsgemeinschaft (DFG, German Research Foundation) - 577598009. 

\section*{Data Availability Statement}
The \textsc{CBO}q\textsc{Chem} package and data relevant for Fig.\ref{fig.cbo_channel} are available at \url{github.com/quantumfishswims/CBOqChem}. 

\section*{Conflict of Interest}
The authors have no conflicts to disclose.

\renewcommand{\thesection}{}
\section*{Appendix}

\setcounter{equation}{0}
\renewcommand{\theequation}{\thesubsection.\arabic{equation}}
\subsection{Details on Dipole Fluctuation Correction}
\label{subsec.details_cbo_fock}
We consider the dipole fluctuation correction in the CBO-Fock matrix (\textit{cf.} Eq.\eqref{eq.crp_fockian}) and expand the third term with the help of Eq.\eqref{eq.dipole_origin} as
\begin{multline}
\sum_k
(
d^{pk}_\lambda
+
\Delta_\lambda
\delta_{pk}
)
(
d^{kq}_\lambda
+
\Delta_\lambda
\delta_{kq}
)
\\
=
\sum_k
(
d^{pk}_\lambda
d^{kq}_\lambda
+
d^{kq}_\lambda
\Delta_\lambda
\delta_{pk}
+
d^{pk}_\lambda
\Delta_\lambda
\delta_{kq}
+
\Delta^2_\lambda
\delta_{pk}
\delta_{kq}
)
\,.
\end{multline} 
where summation is restricted to occupied orbitals. For the occupied subspace, we find with $p=i$ and $q=j$
\begin{align}
O^{ij}_\lambda
&\to
O^{ij}_\lambda
+
2
\Delta_\lambda
d^{ij}_\lambda
+
\Delta^2_\lambda
\delta_{ij}
\quad,
\vspace{0.2cm}
\\
\sum_k
d^{ik}_\lambda
d^{kj}_\lambda
&\to
\sum_k
d^{ik}_\lambda
d^{kj}_\lambda
+
2
\Delta_\lambda
d^{ij}_\lambda
+
\Delta^2_\lambda
\delta_{ij}
\quad,
\end{align}
where the bilinear DSE contribution in the second line acquires both a linear and a quadratic term in $\Delta_\lambda$. For the virtual subspace with $p=a$ and $q=b$, we obtain in contrast
\begin{align}
O^{ab}_\lambda
&\to
O^{ab}_\lambda
+
2
\Delta_\lambda
d^{ab}_\lambda
+
\Delta^2_\lambda
\delta_{ab}
\quad,
\vspace{0.2cm}
\\
\sum_k
d^{ak}_\lambda
d^{kb}_\lambda
&\to
g^2_0
\sum_k
d^{ak}_\lambda
d^{kb}_\lambda
\quad,
\end{align}
where \textit{both} linear \textit{and} quadratic terms vanish identically in the second line as Kronecker deltas involve mixed pairs of occupied-virtual indices. The occupied-virtual component of the Fock matrix is origin invariant as observable from
\begin{align}
O^{ai}_\lambda
&\to
O^{ai}_\lambda
+
2\Delta_\lambda
d^{ai}_\lambda
\quad,
\vspace{0.2cm}
\\
\sum_k
d^{ak}_\lambda
d^{ki}_\lambda
&\to
\sum_k
d^{ak}_\lambda
d^{ki}_\lambda
+
2\Delta_\lambda
d^{ai}_\lambda
\quad,
\end{align}
where the $\Delta_\lambda$-dependent term cancels in the CBO-Fock matrix.

\setcounter{equation}{0}
\renewcommand{\theequation}{\thesubsection.\arabic{equation}}
\subsection{Details on CBO-RCCD Channels}
\label{subsec.cbo_rccd_channels}

\subsubsection{CBO-Fock Terms}
With relations \eqref{eq.fock_oo_origin} and \eqref{eq.fock_vv_origin}, we find for vv-terms
\begin{align}
\Delta 
\tilde{f}^{ac}_\lambda 
t^{cb}_{ij}
&\to
\Delta 
\tilde{f}^{ac}_\lambda 
t^{cb}_{ij}
+
g^2_0
(
\Delta_\lambda
d^{ac}_\lambda
t^{cb}_{ij}
+
\tfrac12
\Delta^2_\lambda
t^{ab}_{ij}
)
\quad,
\vspace{0.2cm}
\\
\Delta
\tilde{f}^{cb}_\lambda
t^{ac}_{ij}
&\to
\Delta
\tilde{f}^{cb}_\lambda
t^{ac}_{ij}
+
g^2_0
(
\Delta_\lambda
d^{bc}_\lambda
t^{ac}_{ij}
+
\tfrac12
\Delta^2_\lambda
t^{ab}_{ij}
)
\quad,
\end{align}
and oo-components transform as
\begin{align}
\Delta
\tilde{f}^{ki}_\lambda
t^{ab}_{kj}
&\to
\Delta
\tilde{f}^{ki}_\lambda
t^{ab}_{kj}
-
g^2_0
(
\Delta_\lambda
d^{ki}_\lambda
t^{ab}_{kj}
+
\tfrac12
\Delta^2_\lambda
t^{ab}_{ij}
)
\quad,
\vspace{0.2cm}
\\
\Delta
\tilde{f}^{kj}_\lambda
t^{ab}_{ik}
&\to
\Delta
\tilde{f}^{kj}_\lambda
t^{ab}_{ik}
-
g^2_0
(
\Delta_\lambda
d^{kj}_\lambda
t^{ab}_{ik}
+
\tfrac12
\Delta^2_\lambda
t^{ab}_{ij}
)
\quad.
\end{align}
Respective Fock-shifts for virtual and occupied subspaces are given by Eqs.\eqref{eq.fock_shift_vv}-\eqref{eq.fock_shift_oo} and satisfy
\begin{align}
P_{ij}P_{ab}
\Delta^\mathrm{vv}_{aibj}
&=
\bar{\Delta}^\mathrm{vv}_{aibj}
\quad,
\vspace{0.2cm}
\\
P_{ij}P_{ab}
\Delta^\mathrm{oo}_{aibj}
&=
\bar{\Delta}^\mathrm{oo}_{aibj}
\quad.
\end{align}
The inverse transformation is equally valid since
\begin{align}
P^2_{ij}P^2_{ab}
\Delta^\mathrm{oo}_{aibj}
=
\Delta^\mathrm{oo}_{aibj}
=
P_{ij}P_{ab}
\bar{\Delta}^\mathrm{oo}_{aibj}
\quad,
\end{align}
where we exploited $P^2_{ij}=1=P^2_{ab}$, respectively. We may thus compactly write
\begin{align}
\mathrm{F}^\mathrm{vv}_{aibj}
&=
\sum_c
\Delta
\tilde{f}^{ac}_\lambda
t^{cb}_{ij}
+
\Delta^\mathrm{vv}_{aibj}
\quad,
\vspace{0.2cm}
\\
\mathrm{\bar{F}}^\mathrm{vv}_{aibj}
&=
\sum_c
\Delta
\tilde{f}^{cb}_\lambda
t^{ac}_{ij}
+
\bar{\Delta}^\mathrm{vv}_{aibj}
\quad,
\vspace{0.2cm}
\\
\mathrm{F}^\mathrm{oo}_{aibj}
&=
\sum_k
\Delta
\tilde{f}^{ki}_\lambda
t^{ab}_{kj}
-
\Delta^\mathrm{oo}_{aibj}
\quad,
\vspace{0.2cm}
\\
\mathrm{\bar{F}}^\mathrm{oo}_{aibj}
&=
\sum_k
\Delta
\tilde{f}^{kj}_\lambda
t^{ab}_{ik}
-
\bar{\Delta}^\mathrm{oo}_{aibj}
\quad,
\end{align}
such that
\begin{multline}
\mathrm{F}^{ab}_{ij}
\to
\mathrm{F}^\mathrm{vv}_{aibj}
+
\mathrm{\bar{F}}^\mathrm{vv}_{aibj}
-
\mathrm{F}^\mathrm{oo}_{aibj}
-
\mathrm{\bar{F}}^\mathrm{oo}_{aibj}
\\
=
\mathrm{F}^{ab}_{ij}
+
\Delta^\mathrm{vv}_{aibj}
+
\bar{\Delta}^\mathrm{vv}_{aibj}
+
\Delta^\mathrm{oo}_{aibj}
+
\bar{\Delta}^\mathrm{oo}_{aibj}
\quad,
\end{multline}
as given in Eq.\eqref{eq.rccd_fock_shift}.

\subsubsection{Linear Ladder Terms}
Linear ladder terms in Eq.\eqref{eq.rccd_ladder} read 
\begin{align}
L^\mathrm{vvvv}_{aibj}
&=
\sum_{cd}
\tilde{g}_{acbd}
t^{cd}_{ij}
=
\sum_{cd}
(
g_{acbd}
+
g^2_0
d^{ac}_\lambda
d^{bd}_\lambda
)
t^{cd}_{ij}
\,,
\vspace{0.2cm}
\\
L^\mathrm{oooo}_{aibj}
&=
\sum_{kl}
\tilde{g}_{kilj}
t^{ab}_{kl}
=
\sum_{kl}
(
g_{kilj}
+
g^2_0
d^{ki}_\lambda
d^{lj}_\lambda
)
t^{ab}_{kl}
\,,
\end{align}
and the DSE-component transforms as
\begin{align}
d^{ac}_\lambda
d^{bd}_\lambda
&\to
d^{ac}_\lambda
d^{bd}_\lambda
+
\Delta_\lambda
d^{ac}_\lambda
\delta_{bd}
+
\Delta_\lambda
d^{bd}_\lambda
\delta_{ac}
+
\Delta^2_\lambda
\delta_{ac}
\delta_{bd}
\,,
\vspace{0.2cm}
\\
d^{ki}_\lambda
d^{lj}_\lambda
&\to
d^{ki}_\lambda
d^{lj}_\lambda
+
\Delta_\lambda
d^{ki}_\lambda
\delta_{lj}
+
\Delta_\lambda
d^{lj}_\lambda
\delta_{ki}
+
\Delta^2_\lambda
\delta_{ki}
\delta_{lj}
\,.
\end{align}
Individual terms accordingly transform as
\begin{align}
&
\tilde{g}_{acbd}
t^{cd}_{ij}
+
\dfrac{g^2_0}{2}
(
\Delta_\lambda
d^{ac}_\lambda
t^{cb}_{ij}
+
\Delta_\lambda
d^{bd}_\lambda
t^{ad}_{ij}
+
\Delta^2_\lambda
t^{ab}_{ij}
)
\nonumber
\vspace{0.2cm}
\\
=&
\tilde{g}_{acbd}
t^{cd}_{ij}
+
(
\Delta^\mathrm{vv}_{aibj}
+
\bar{\Delta}^\mathrm{vv}_{aibj}
)
\quad,
\end{align}
where we exploited Eqs.\eqref{eq.fock_shift_vv}-\eqref{eq.fock_shift_oo} to simplify the shift correction. The second contribution follows as
and
\begin{align}
&
\tilde{g}_{kilj}
t^{ab}_{kl}
+
g^2_0
(
\Delta_\lambda
d^{ki}_\lambda
t^{ab}_{kj}
+
\Delta_\lambda
d^{kj}_\lambda
t^{ab}_{ik}
+
\Delta^2_\lambda
t^{ab}_{ij}
)
\nonumber
\vspace{0.2cm}
\\
=&
\tilde{g}_{kilj}
t^{ab}_{kl}
+
(
\Delta^\mathrm{oo}_{aibj}
+
\bar{\Delta}^\mathrm{oo}_{aibj}
)
\quad.
\end{align}
Linear ladder terms are symmetric under the action of $P(ab\vert ij)$ such that
\begin{align}
L^\mathrm{vvvv}_{aibj}
&\to
\sum_{cd}
\tilde{g}_{acbd}
t^{cd}_{ij}
+
\Delta^\mathrm{vv}_{aibj}
+
\bar{\Delta}^\mathrm{vv}_{aibj}
\quad,
\vspace{0.2cm}
\\
L^\mathrm{oooo}_{aibj}
&\to
\sum_{kl}
\tilde{g}_{kilj}
t^{ab}_{kl}
+
\Delta^\mathrm{oo}_{aibj}
+
\bar{\Delta}^\mathrm{oo}_{aibj}
\quad.
\end{align}
Note, the quadratic ladder contribution is inherently origin-independent and does therefore not influence the discussion.

\subsubsection{Linear Exchange-Ring Terms}
Linear exchange-ring terms are given in the first line of Eq.\eqref{eq.rccd_xring} as
\begin{align}
\mathrm{xR}^{oovv}_{aibj}
&=
-
\sum_{kc}
\tilde{g}_{kiac}
t^{cb}_{kj}
\quad,
\\
&=
-
\sum_{kc}
(
g_{kiac}
+
g^2_0
d^{ki}_\lambda
d^{ac}_\lambda
)
t^{cb}_{kj}
\quad,
\end{align}
and
\begin{align}
\mathrm{x\bar{R}}^{oovv}_{aibj}
&=
P_{ij}P_{ab}
\mathrm{xR}^{oovv}_{aibj}
\quad.
\end{align}
The first expression turns with
\begin{align}
d^{ki}_\lambda
d^{ac}_\lambda
&\to
d^{ki}_\lambda
d^{ac}_\lambda
+
\Delta_\lambda
d^{ki}_\lambda
\delta_{ac}
+
\Delta_\lambda
d^{ac}_\lambda
\delta_{ki}
+
\Delta^2_\lambda
\delta_{ki}
\delta_{ac}
\,,
\end{align}
into
\begin{align}
&
-
\tilde{g}_{kiac}
t^{cb}_{kj}
-
g^2_0
(
\Delta_\lambda
d^{ki}_\lambda
t^{ab}_{kj}
+
\Delta_\lambda
d^{ac}_\lambda
t^{cb}_{ij}
+
\Delta^2_\lambda
t^{ab}_{ij}
)
\,,
\nonumber
\vspace{0.2cm}
\\
=&
-
\tilde{g}_{kiac}
t^{cb}_{kj}
-
\Delta^\mathrm{oo}_{aibj}
-
\Delta^\mathrm{vv}_{aibj}
\quad,
\end{align}
such that
\begin{align}
\mathrm{xR}^{oovv}_{aibj}
&\to
-
\sum_{kc}
(
\tilde{g}_{kiac}
t^{cb}_{kj}
+
\Delta^\mathrm{oo}_{aibj}
+
\Delta^\mathrm{vv}_{aibj}
)
\quad,
\vspace{0.2cm}
\\
\mathrm{x\bar{R}}^\mathrm{oovv}_{aibj}
&\to
-
\sum_{kc}
(
\tilde{g}_{kjbc}
t^{ac}_{ik}
+
\bar{\Delta}^\mathrm{oo}_{aibj}
+
\bar{\Delta}^\mathrm{vv}_{aibj}
)
\quad.
\end{align} 
The remaining terms in Eq.\eqref{eq.rccd_xring} are origin-invariant.

\subsubsection{Linear Crossed-Ring Terms}
The remaining origin-independence in CBO-RCCD amplitude equations is traced back to linear crossed-ring terms in the first line of Eq.\eqref{eq.cring_rccd}. There, we have
\begin{align}
\mathrm{cR}^{oovv}_{aibj}
&=
-
\sum_{kc}
\tilde{g}_{kibc}
t^{ac}_{kj}
\quad,
\vspace{0.2cm}
\\
&=
-
\sum_{kc}
(
g_{kibc}
+
g^2_0
d^{ki}_\lambda
d^{bc}_\lambda
)
t^{ac}_{kj}
\quad,
\end{align}
and
\begin{align}
\mathrm{c\bar{R}}^{oovv}_{aibj}
&=
P_{ij}
P_{ab}
\mathrm{cR}^{oovv}_{aibj}
\quad,
\end{align}
Note, summation runs here over occupied and virtual indices of two different excitations (different index positions) in contrast to the exchange-ring component where only one excitation process was involved (same index position). The shifted version of the first expression is determined by
\begin{align}
d^{ki}_\lambda
d^{bc}_\lambda
&\to
d^{ki}_\lambda
d^{bc}_\lambda
+
\Delta_\lambda
d^{ki}_\lambda
\delta_{bc}
+
\Delta_\lambda
d^{bc}_\lambda
\delta_{ki}
+
\Delta^2_\lambda
\delta_{ki}
\delta_{bc}
\,,
\end{align}
which leads to
\begin{align}
&
-
\tilde{g}_{kibc}
t^{ac}_{kj}
-
g^2_0
(
\Delta_\lambda
d^{ki}_\lambda
t^{ab}_{kj}
+
\Delta_\lambda
d^{bc}_\lambda
t^{ac}_{ij}
+
\Delta^2_\lambda
t^{ab}_{ij}
)
\nonumber
\vspace{0.2cm}
\\
=&
-
\tilde{g}_{kibc}
t^{ac}_{kj}
-
\Delta^\mathrm{oo}_{aibj}
-
\bar{\Delta}^\mathrm{vv}_{aibj}
\quad,
\end{align}
such that
\begin{align}
\mathrm{cR}^{oovv}_{aibj}
&=
-
\sum_{kc}
(
\tilde{g}_{kibc}
t^{ac}_{kj}
+
\Delta^\mathrm{oo}_{aibj}
+
\bar{\Delta}^\mathrm{vv}_{aibj}
)
\quad,
\vspace{0.2cm}
\\
\mathrm{c\bar{R}}^{oovv}_{aibj}
&=
-
\sum_{kc}
(
\tilde{g}_{kibc}
t^{ac}_{kj}
+
\bar{\Delta}^\mathrm{oo}_{aibj}
+
\Delta^\mathrm{vv}_{aibj}
)
\quad.
\end{align}
The quadratic crossed-ring contribution in Eq.\eqref{eq.cring_rccd} is origin-invariant. 
\begin{figure*}[hbt!]
\begin{center}
\includegraphics[scale=1.0]{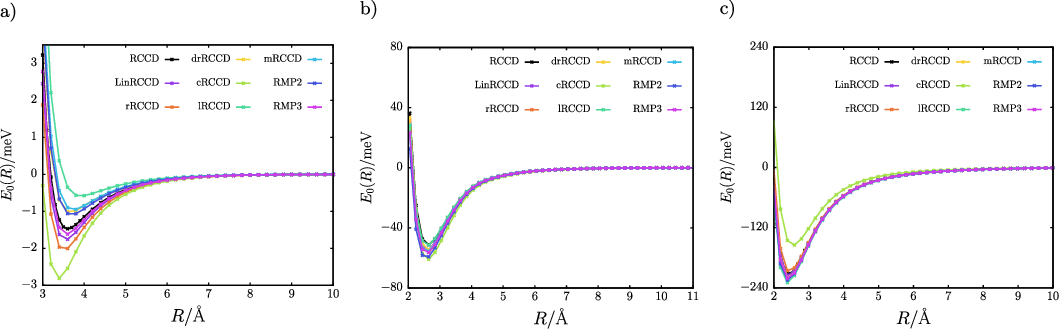}
\end{center}
\renewcommand{\baselinestretch}{1.}
\caption{Interaction potentials of selected molecular dimer models relative to dissociation limit for a) van-der-Waals ((H$_2$)$_2$), b) dipole-induced-dipole (CH$_4$-H$_2$O) and c) dipole-dipole ((H$_2$O)$_2$) interactions obtained with different (approximate) RCCD methods and a aug-cc-pVDZ basis set.}
\label{fig.dimer_dissociation}
\end{figure*}

\subsection{Details on CBO-RMP3}
\label{subsec.rmpn}
CBO-RMP3 is realized via amplitude equations\cite{shavitt2009}
\begin{multline}
\tilde{\Delta}^{ab}_{ij}
t^{ab(2)}_{ij}
=
\tilde{g}_{aibj}
+
\mathrm{F}^{ab}_{ij}(t^{(1)}_2)
+
\mathrm{linL}^{ab}_{ij}(t^{(1)}_2)
\\
+
\mathrm{linR}^{ab}_{ij}(t^{(1)}_2)
+
\mathrm{lincR}^{ab}_{ij}(t^{(1)}_2)
\quad,
\label{eq.cbo_rmp3}
\end{multline}
with $t^{(1)}_2$ being generic CBO-RMP2 amplitudes and linearized channels are given by
\begin{align}
\mathrm{linL}^{ab}_{ij}(t^{(1)}_2)
&=
\sum_{cd}
\tilde{g}_{acbd}
t^{cd(1)}_{ij}
+
\sum_{kl}
\tilde{g}_{kilj}
t^{ab(1)}_{kl}
\,,
\vspace{0.2cm}
\\
\mathrm{lindR}^{ab}_{ij}(t^{(1)}_2)
&=
2
P(ij\vert ab)
\sum_{kc}
\tilde{g}_{kcbj}
t^{ac(1)}_{ik}
\quad,
\vspace{0.2cm}
\\
\mathrm{linxR}^{ab}_{ij}(t^{(1)}_2)
&=
-
P(ij\vert ab)
\sum_{kc}
(
\tilde{g}_{kiac}
t^{cb(1)}_{kj}
+
\tilde{g}_{kcbj}
t^{ac(1)}_{ki}
)
\,,
\vspace{0.2cm}
\\
\mathrm{lincR}^{ab}_{ij}(t^{(1)}_2)
&=
-
P(ij\vert ab)
\sum_{kc}
\tilde{g}_{kibc}
t^{ac(1)}_{kj}
\quad,
\end{align}
with
\begin{align}
\mathrm{linR}^{ab}_{ij}
&=
\mathrm{lindR}^{ab}_{ij}
+
\mathrm{linxR}^{ab}_{ij}
\quad.
\end{align}
CBO-LinRCCD amplitude equations follow straightforwardly from Eq.\eqref{eq.cbo_rmp3} via replacing $t^{(1)}_2$ and $t^{(2)}_2$ by exact amplitudes, $t_2$, respectively. From this perspective MP2 and MP3 schemes can be understood as approximations of the form
\begin{align}
t_2
\approx
(t_2)_\mathrm{mp2}
=
t^{(1)}_2
\quad,\,
t_2
\approx
(t_2)_\mathrm{mp3}
=
t^{(1)}_2
+
t^{(2)}_2
\,,
\end{align}
whereas $t_2\approx(t_2)_\mathrm{lin}$ takes into account higher-order contributions $t^{(n)}_2,\,n>2$ but retains linearity of the amplitude equations.

\subsection{Molecular Interaction Potentials}
\label{subsec.dimer_dissociation}
Reference results for cavity-free interaction potentials discussed in Sec.\ref{sec.num_exp} obtained on a RCCD/aug-cc-pVDZ level of theory via PySCF.


%


\begin{thebibliography}{200}



\bibitem{ebbesen2016} Ebbesen, T.W. Hybrid light-matter states in a molecular and material science perspective. \textit{Acc. Chem. Res.} \textbf{49}, 2403 (2016).

\bibitem{garciavidal2021} Garcia-Vidal, F.J.; Ciuti, C.; Ebbesen, T.W. Manipulating matter by strong coupling to vacuum fields. \textit{Science} \textbf{373}, 6551 (2021).

\bibitem{craig1984} Craig, D. P.; Thirunamachandran, T. Molecular Quantum Electrodynamics: An Introduction to Radiation-Molecule Interactions. Dover Publications, Mineaola, New York, 1984.

\bibitem{ruggenthaler2023} Ruggenthaler, M.; Sidler, D.; Rubio, A. Understanding Polaritonic Chemistry from Ab Initio Quantum Electrodynamics. \textit{Chem. Rev.} \textbf{123}, 11191 (2023).


\bibitem{schwartz2011} Schwartz, T.; Hutchison, J.A.; Genet, C.; Ebbesen, T.W. Reversible Switching of Ultrastrong Light-Molecule Coupling. \textit{Phys. Rev. Lett.} \textbf{106}, 196405 (2011).

\bibitem{hutchison2012} Hutchison, J.A.; Schwartz, T.; Genet, C.; Devaux, E.;  Ebbesen, T.W. Modifying Chemical Landscapes by Coupling to Vacuum Fields. \textit{Angew. Chem. Int. Ed.} \textbf{51}, 1592 (2012).

\bibitem{shalabney2015} Shalabney, A.; George, J.; Hutchison, J.A.; Pupillo, G.; Genet, C.; Ebbesen, T.W. Coherent coupling of molecular resonators with a microcavity mode. \textit{Nat. Commun.} \textbf{6}, 5981 (2015).

\bibitem{long2015} Long, J.P.; Simpkins, B.S. Coherent coupling between a molecular vibration and Fabry-Perot optical cavity to give hybridized states in the strong coupling limit. \textit{ACS Photonics} \textbf{2}, 130 (2015).

\bibitem{thomas2016} Thomas, A.; George, J.; Shalabney, A.; Dryzhakov, M.; Varma, S.J.; Moran, J.; Chervy, T.; Zhong, X.; Devaux, E.; Genet, C.; Hutchison, J.A.; Ebbesen, T.W. Ground-state chemical reactivity under vibrational coupling to the vacuum electromagnetic field. \textit{Angew. Chem. Int. Ed.} \textbf{55}, 11462 (2016).



\bibitem{ruggenthaler2018} Ruggenthaler, M.; Tancogne-Dejean, N.; Flick, J.; Appel, H.; Rubio, A. From a Quantum-Electrodynamical Light-Matter Description to Novel Spectroscopies. \textit{Nat. Rev. Chem.} \textbf{2}, 0118 (2018).

\bibitem{rokaj2018} Rokaj, V.; Welakuh, D.M.; Ruggenthaler, M.; Rubio, A. Light-Matter Interaction in the Long-Wavelength Limit: No Ground-State without Dipole Self-Energy. \textit{J. Phys. B} \textbf{51}, 034005 (2018).

\bibitem{flick2017} Flick, J.; Ruggenthaler, M.; Appel, H.; Rubio, A. Atoms and molecules in cavities, from weak to strong coupling in quantum-electrodynamics (QED) chemistry. \textit{PNAS} \textbf{114}, 3026 (2017).

\bibitem{flick2017cbo} Flick, J.; Appel, H.; Ruggenthaler, M.; Rubio, A. Cavity Born-Oppenheimer approximation for correlated electron-nuclear-photon systems. \textit{J. Chem. Theory Comput.} \textbf{13}, 1616, (2017).

\bibitem{fischer2023} Fischer, E.W.; Saalfrank, P. Beyond Cavity Born-Oppenheimer: On Nonadiabatic Coupling and Effective Ground State Hamiltonians in Vibro-Polaritonic Chemistry. \textit{J. Chem. Theory Comput.} \textbf{19}, 7215 (2023).



\bibitem{haugland2020} Haugland, T.; Ronca, E.; Kj\o nstad, E.; Rubio, A.; Koch, H. Coupled cluster theory for molecular polaritons: Changing ground and excited states. \textit{Phys. Rev. X} \textbf{10}, 041043 (2020).

\bibitem{bauer2023} Bauer, M.; Dreuw, A. Perturbation theoretical approaches to strong light-matter coupling in ground and excited electronic states for the description of molecular polaritons. \textit{J. Chem. Phys.} \textbf{158}, 124128 (2023).

\bibitem{riso2022} Riso, R.R.; Haugland, T.S.; Ronca, E.; Koch, H. Molecular orbital theory in cavity QED environments. \textit{Nat. Commun.} \textbf{13}, 1368 (2022).

\bibitem{elmoutaoukal2025} El Moutaoukal, Y.; Riso, R.R.; Castagnola, M.; Ronca, E.; Koch, H. Strong Coupling M\o ller-Plesset Perturbation Theory. \textit{J. Chem. Theory Comput.} \textbf{21}, 3981 (2025).


\bibitem{schnappinger2023} Schnappinger, T.; Sidler, D.; Ruggenthaler, M.; Rubio, A., Kowalewski, M. Cavity Born-Oppenheimer Hartree-Fock Ansatz: Light-Matter Properties of Strongly Coupled Molecular Ensembles. \textit{J. Phys. Chem. Lett.} \textbf{14}, 8024 (2023).

\bibitem{angelico2023} Angelico, S.; Haugland, T.S.; Ronca, E.; Koch, H. Coupled cluster cavity Born-Oppenheimer approximation for electronic strong coupling. \textit{J. Chem. Phys.} \textbf{159}, 214112 (2023).

\bibitem{fischer2024} Fischer, E.W. Cavity-modified local and non-local electronic interactions in molecular ensembles under vibrational strong coupling. \textit{J. Chem. Phys.} \textbf{161}, 164112 (2024).

\bibitem{fischer2025} Fischer, E.W. Cavity Born-Oppenheimer Coupled Cluster Theory: Towards Electron Correlation in the Vibrational Strong Light-Matter Coupling Regime. \textit{J. Chem. Theory Comput.} \textbf{21}, 12081 (2025).


\bibitem{shavitt2009} Shavitt, I.; Bartlett, R.J. Many-Body Methods in Chemistry and Physics. MBPT and Coupled-Cluster Theory. Cambridge University Press, Cambridge, United Kingdom, 2009.

\bibitem{scuseria2008} Scuseria, G.E.; Henderson, T.M.; Sorensen, D.C. The ground state correlation energy of the random phase approximation from a ring coupled cluster doubles approach. \textit{J. Chem. Phys.} \textbf{129}, 231101 (2008).

\bibitem{scuseria2013} Scuseria, G.E.; Henderson, T.M.; Bulik, I.W. Particle-particle and quasiparticle random phase approximations: Connections to coupled cluster theory. \textit{J. Chem. Phys.} \textbf{139}, 104113 (2013).

\bibitem{shepherd2014} Shepherd, J.J.; Henderson, T.M.; Scuseria, G.E. Coupled cluster channels in the homogeneous electron gas. \textit{J. Chem. Phys.} 140, 124102 (2014).

\bibitem{deprince2026} DePrince III, A.E.; Yuwono, S.H.; Eshuis, H. Cavity quantum electrodynamics ring coupled cluster and the random phase approximation. \textit{J. Chem. Phys.} \textbf{164}, 184113 (2026).

\bibitem{nooijen1992} Nooijen, M. The Coupled Cluster Green's Function. A perturbative diagrammatric view on many-electron theory. Dissertation. Vrije Universiteit Amsterdam (1992).



\bibitem{sun2018} Q. Sun, T. C. Berkelbach, N. S. Blunt, G. H. Booth, S. Guo, Z. Li, J. Liu, J. McClain, S. Sharma, S. Wouters, and G. K.-L. Chan. PySCF: the Python-based simulations of chemistry framework. \textit{WIREs Comput. Mol. Sci.} \textbf{8}, e1340 (2018).

\bibitem{sun2020} Q. Sun, X. Zhang, S. Banerjee, P. Bao, M. Barbry, N. S. Blunt, N. A. Bogdanov, G. H. Booth, J. Chen, Z.-H. Cui, J. J. Eriksen, Y. Gao, S. Guo, J. Hermann, M. R. Hermes, K. Koh, P. Koval, S. Lehtola, Z. Li, J. Liu, N. Mardirossian, J. D. McClain, M. Motta, B. Mussard, H. Q. Pham, A. Pulkin, W. Purwanto, P. J. Robinson, E. Ronca, E. R. Sayfutyarova, M. Scheurer, H. F. Schurkus, J. E. T. Smith, C. Sun, S.-N. Sun, S. Upadhyay, L. K. Wagner, X. Wang, A. White, J. Daniel Whitfield, M. J. Williamson, S. Wouters, J. Yang, J. M. Yu, T. Zhu, T. C. Berkelbach, S. Sharma, A. Yu. Sokolov, and G. K.-L. Chan. Recent developments in the PySCF program package. \textit{J. Chem. Phys.} \textbf{153}, 024109 (2020).

\bibitem{gitcboqchem} \url{github.com/quantumfishswims/CBOqChem}





\end{thebibliography}
\end{document}